\documentclass[preprint,12pt]{elsarticle}
\usepackage{graphicx,amsmath,amssymb,hyperref,natbib,booktabs}
\journal{Elsevier Book Chapter}
\begin{document}
\begin{frontmatter}
\title{What Atomistic Studies of Amorphous Silicon Have Taught Us About Disorder}
\author[ou]{D. A. Drabold}
\address[ou]{Department of Physics and Astronomy, Ohio University, Athens, OH, USA}
\begin{abstract}
Amorphous silicon is the prototypical disordered semiconductor. This paper emphasizes three themes linking the topology of the network to electronic structure and transport properties. Local chemistry survives despite the disorder, disorder self-organizes, and function follows connectivity. We show that filamentary networks exist in the material and that these impact the electronic band edges and band tails, and both electrical and thermal transport. Recent work separates where current and heat are carried from where a local change would alter them. Enhanced modulation of electronic tail states by phonons has significance for applications.
\end{abstract}


\end{frontmatter}

\section*{Acknowledgements}
I gratefully acknowledge the many students and collaborators whose work and discussions shaped the results reviewed here.

\section{Introduction}

Amorphous silicon (a-Si) occupies a unique position in condensed-matter physics. It is a technologically important material and one of the most important model systems for understanding atomic-scale disorder\cite{streetwait1992hydrogenated}. Few materials have been studied as extensively by atomistic simulation, and few have contributed as much to the modern understanding of how structure, electronic properties, and transport emerge in systems lacking long-range crystalline order. Structural modeling of a-Si has a long and complex history masterfully covered by a recent review\cite{lewis2022fifty}.

Much of solid-state physics was built by exploiting the concept of translational symmetry, and many of its key tools---Bloch states, band structure, reciprocal space, and phonon dispersion relations---depend upon that symmetry. In amorphous materials, translational order is absent, so it was expected that the loss of periodicity would lead to a corresponding loss of structural and electronic organization. Fundamental theory of disordered systems advanced dramatically from the 1950s to the 1970s\cite{Ziman1979,cusack,Zallen1983,elliottbook}. Decades of atomistic simulation have further enhanced and aided our understanding of disorder\cite{lewis2022fifty}. 

Rather than eliminating organization, disorder replaces one kind of organization with another. In a-Si, local tetrahedral bonding survives despite the loss of long-range periodicity, and electronic states are determined primarily by local bonding environments\cite{WeaireThorpe1971}. As we emphasize here, relatively subtle structural disorder develops correlations that extend across multiple length scales. Charge and heat transport emerge through connected subnetworks embedded within the amorphous matrix. Large-scale simulations reveal substantial structural heterogeneity that is largely invisible to conventional structural probes.

These developments motivate a reinterpretation of amorphous silicon: a locally ordered, self-organized, heterogeneous network whose properties emerge from patterns of connectivity. We emphasize three recurring themes: local chemistry survives; disorder self-organizes; and transport follows connectivity. These ideas likely extend to other disordered systems.

\section{Local Tetrahedral Bonding survives}

A conceptual advance was the continuous-random-network (CRN) concept\cite{Zachariasen1932, WrightThorpeCRN}\cite{wright2013eighty}. Zachariasen's original ideas concerning network glasses established the possibility that a material could retain well-defined local bonding while lacking translational symmetry (long-range order). For tetrahedral semiconductors such as silicon, these ideas were subsequently adapted into the CRN framework in which each silicon atom remains approximately fourfold coordinated while bond angles and ring statistics are allowed to vary. The resulting structure possesses local tetrahedral order without long-range periodicity. Once local order and long-range order were separated conceptually, atomistic modeling became possible. The challenge shifted from describing a modified crystal to constructing increasingly realistic models of a disordered tetrahedral network starting with the "ball and stick" models of Polk\cite{Polk1971,lewis2022fifty}.

The practical realization of the CRN concept was the bond-switching algorithm introduced by Wooten, Winer, and Weaire (WWW)\cite{WWW1985}. The WWW method generated amorphous-silicon models that reproduced key experimental structural signatures within a tetrahedral bonding network. Subsequent research produced a variety of improvements\cite{Djordjevic1995,barkema2000high}. Activation--relaxation\cite{barkema1996event,barkema2000high, MousseauThisVolume} methods enabled a more fundamental exploration of the energy landscape of disordered Si.

The present understanding of amorphous and glassy materials depends on the concepts of short-, medium- and long-range order\cite{elliottbook}. Diffraction experiments  demonstrated the absence of crystalline periodicity,  and yet a-Si had an optical gap not very different from the crystal, a puzzling point for solid state theory at the time\cite{Ziman1979}\cite{WeaireThorpe1971}.

The intuitively natural way to make a computer model of an amorphous semiconductor is to mimic the glass transition: simulate an equilibrated liquid, apply some form of dissipative dynamics until the structure is dynamically arrested, and hope that the resulting structure is realistic. Early calculations of this type\cite{kluge1987amorphous}\cite{car1988structural}\cite{vstich1991amorphous} \cite{drabold1990molecular}\cite{igram2018large} invariably exhibited too many coordination defects, which in turn led to poor agreement with experimentally inferred electronic densities of states or optical properties. Such simulations were long eclipsed by WWW-type calculations, which produced more experimentally credible structures, both structurally and electronically. Density-functional theory improved the description of local bonding, electronic structure, and interatomic interactions, but still tended to produce too many coordination defects.

A significant recent development is the discovery of machine-learning potentials (e.g., Ref.~\cite{bartok2010gaussian}\cite{rosset2026atomic}), enabling simulations containing thousands or even millions of atoms while retaining near first-principles accuracy. These computations typically scale \textit{linearly} with system size, unlike the cubic (or worse) scaling of standard DFT methods. New frontiers have emerged for disordered Si with such methods\cite{volkernature}\cite{morrow2024understanding}\cite{Rossetnc}\cite{Rosset2026}. 

Despite these methodological differences, the resulting structures show substantial similarities. Bond lengths remain close to crystalline values. Coordination numbers are dominated by fourfold environments. Bond-angle distributions remain centered near the tetrahedral angle, and the degree of broadening is an important metric of network quality\cite{Rosset2026}. The connection between quality of model and structural homogeneity has also been examined\cite{cliffe2017structural}. 

\begin{figure}[t]
\centering
\includegraphics[width=\linewidth]{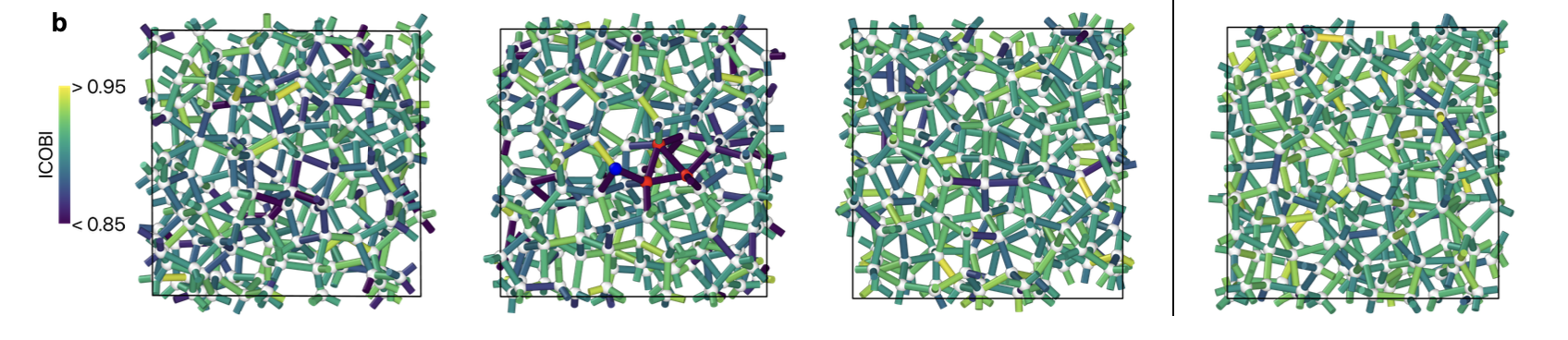}
\caption{%
Representative continuous-random-network models of amorphous silicon. Left to right, structures from Ref.~\cite{Djordjevic1995}, Ref.~\cite{pedersen2017optimal}, Ref.~\cite{zongo2025amorphous}, and Ref.~\cite{Rosset2026}; all panels are original renderings by the author. Atoms are color-coded by coordination (blue/white/red for 3/4/5-fold coordination, respectively), and bonds are color-coded by crystal orbital bond index (ICOBI)\cite{ICOBI} values. Models generated using distinct methodologies illustrate the robustness of local tetrahedral topology despite significant differences in medium-range structural organization.
}
\label{fig:crn}
\end{figure}

The preservation of local environments is significant and demonstrated by a legion of papers: local disorder modifies the geometry but does not destroy it. Figure~\ref{fig:crn} illustrates this with four realistic models of a-Si made in very different ways.

\section{Electronic locality survives disorder}

One of Walter Kohn's many contributions to solid state theory was his clear statement of the ``nearsightedness'' of interatomic interactions: in any material there is a characteristic distance beyond which direct interactions are negligible\cite{Prodan2005NearsightednessOE}. In one sense this is obvious: modestly moving an atom at one point in a solid will have no measurable effect a meter away. On the other hand, for a crystal\footnote{Almost all states are extended through space in amorphous materials as well.}, all Bloch states are extended, and the fact that many states have weight on virtually all atoms might suggest very long-range interactions. The resolution is that, in computing total energies and forces, quantum-mechanical destructive interference causes the effective interatomic interactions to decay in space. 

The single-particle density matrix provides a natural probe of this locality and a way to estimate the associated length scale\footnote{The range of this locality is strongly influenced by the density of electronic states near the Fermi level. \textit{The decay of the density matrix is a fundamental property of any material and determines the non-locality of quantum mechanics for that system.} For insulators (crystalline or amorphous) the density matrix decays exponentially, and for metals it decays as a power law.} for crystals and homogeneously disordered materials\cite{Prodan2005NearsightednessOE}. Realistic calculations for amorphous silicon\cite{zhang2001properties,drabold2009topics,taraskin2002spatial} revealed exponential decay comparable to that expected for insulating systems, reinforcing Kohn's nearsightedness principle and demonstrating that local electronic structure survives even in the absence of translational symmetry.

A useful and closely related perspective is provided by Wannier functions\cite{Kohn1959,Marzari1997}. Whereas Bloch functions emphasize periodicity and reciprocal-space structure, Wannier functions emphasize locality. They provide a real-space representation of electronic states that is more closely aligned with chemical intuition (in the spirit of bonds vs. bands\cite{phillipsbandsandbonds}). Wannier functions decay in space and are typically centered on individual bonds or groups of bonds; they provide an alternative and equally valid description of electronic structure and a natural route to linear-scaling total-energy and force methods within DFT\cite{ordejon1995linear}. A  consequence of nearsightedness is the short-ranged nature of the force-constant (dynamical) matrix\cite{Ugwumadu2025SPTC}.

Computations of Wannier functions are possible for systems without translational symmetry, and energy eigenstates are not required to obtain these functions\cite{stephan1998,stephan2000extended}. For a-Si, they resemble the bonding orbitals expected from tetrahedral covalent chemistry and have a decay length not very different from crystalline silicon (albeit with ``orthogonality wiggles'' away from the reference bond).

\begin{figure}[t]
\centering
\includegraphics[width=0.5\textwidth]{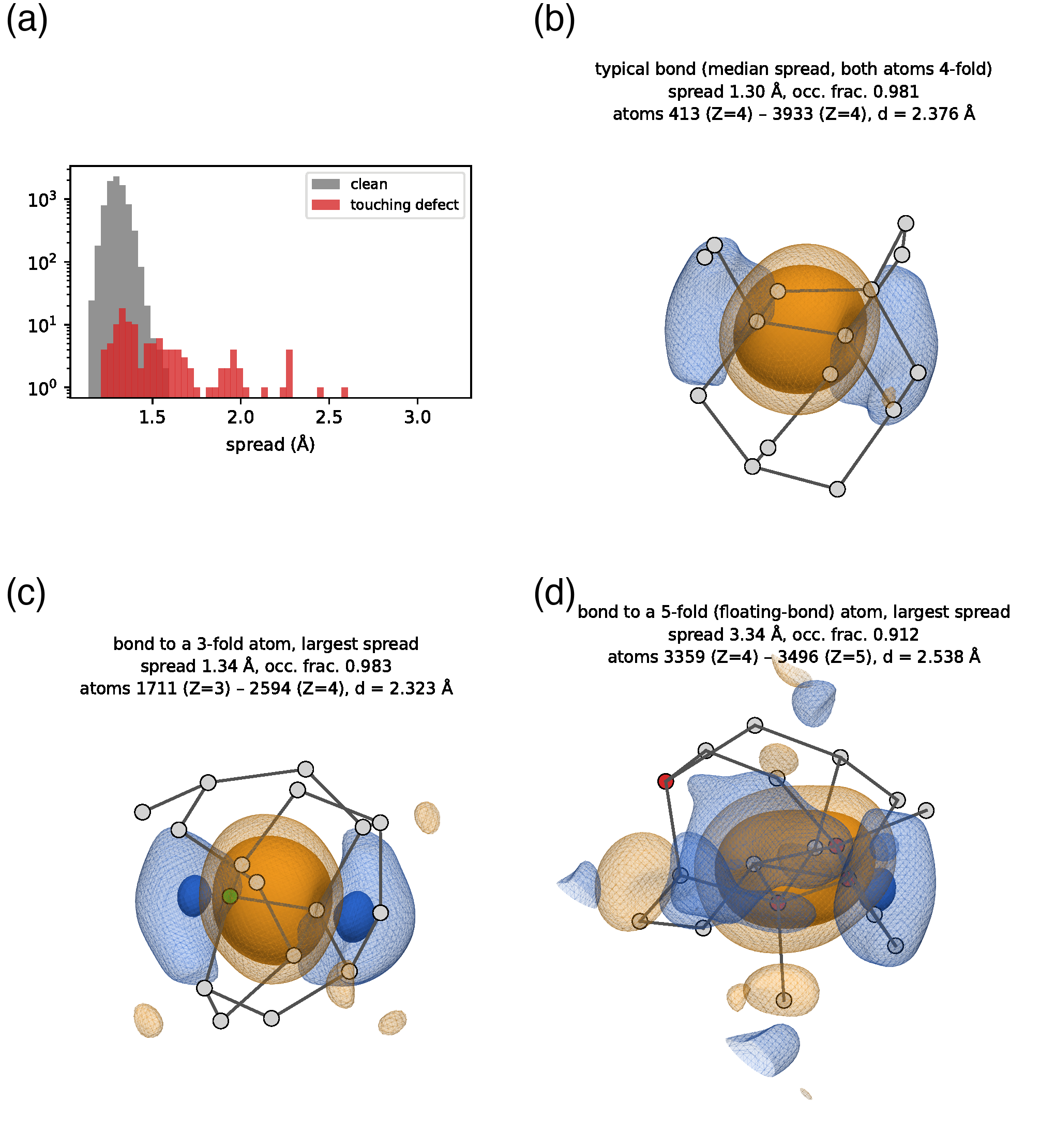}
\caption{
Wannier functions in a 4096-atom model of amorphous silicon, obtained by linear-scaling (Chebyshev-filter plus L\"owdin) methods with a SIESTA Hamiltonian, without diagonalization. (a) Distribution of Wannier-function spreads: functions on defect-free bonds (gray) are compact, while those touching a coordination defect (red) form a long tail. (b) A typical bond between fourfold atoms (spread 1.30~\AA). (c) A bond to a threefold atom. (d) A bond to a fivefold (floating-bond) atom, the most extended function (spread 3.34~\AA). Orange and blue denote positive and negative lobes; solid surfaces are $|w|^2=0.01$~\AA$^{-3}$ and translucent $0.001$~\AA$^{-3}$. Atoms are gray (fourfold), green (threefold) and red (fivefold). Unpublished work of the author's group.
}
\label{fig:wannier}
\end{figure}

Figure~\ref{fig:wannier} illustrates localized Wannier functions in a 4096-atom model of amorphous silicon. A typical bond orbital is spatially compact and confined to a limited portion of the network, while the more extended exceptions are bonds touching coordination defects. Such localized representations demonstrate that the loss of periodicity does not destroy chemical bonding concepts. Instead, bonding remains a highly local phenomenon whose description is largely independent of long-range structural order and more connected to quantities like the magnitude of the optical gap. The lobes of opposite sign (blue) are the features that enforce orthogonality of the Wannier functions.

The persistence of locality provides a connection between
structure and electronic properties. Since the electronic structure remains sensitive to nearby atomic environments, it becomes possible to understand many electronic phenomena in terms of local structural features. Bond-angle distortions, bond-length fluctuations, dangling bonds, floating bonds, and local strain fields all influence the electronic spectrum through their effect on local chemical bonding.

\section{Localization and Self-Organization}

Despite the persistence of tetrahedral order in a-Si, there is a distribution of local environments for the atoms. There are coordination defects, and strains of other kinds. If "sufficiently severe" these may produce localized electronic states near the band edges\cite{Anderson1958, MottDavis1979}.

Localization has occupied a central role in the physics of amorphous semiconductors for decades. Early discussions were strongly influenced by Anderson's work\cite{Anderson1958} and by Mott's subsequent development of mobility-edge concepts\cite{MottDavis1979}. Within this framework,
extended electronic states occupy the interior of the valence and
conduction bands, while localized states populate the tails approaching
the mobility edges. The resulting band-tail states influence optical
absorption, carrier transport, recombination, and many of the practical properties of amorphous silicon.

Tight-binding or density functional simulations allow localization to be analyzed directly in real space. Quantities such as the inverse participation ratio (IPR) quantify the spatial extent of individual eigenstates and reveal the gradual transition from strongly localized tail states to extended band-like states. Such calculations demonstrate that localization and band tailing is not an isolated property of a few exceptional states. Rather, it emerges as a natural consequence of the structural fluctuations that have to be "sufficiently different from the tetrahedral norm"\cite{dong1998atomistic}\cite{ludlam2005universal}.

\begin{figure}[t]
\centering
\makebox[\textwidth][c]{\includegraphics[width=1.05\textwidth]{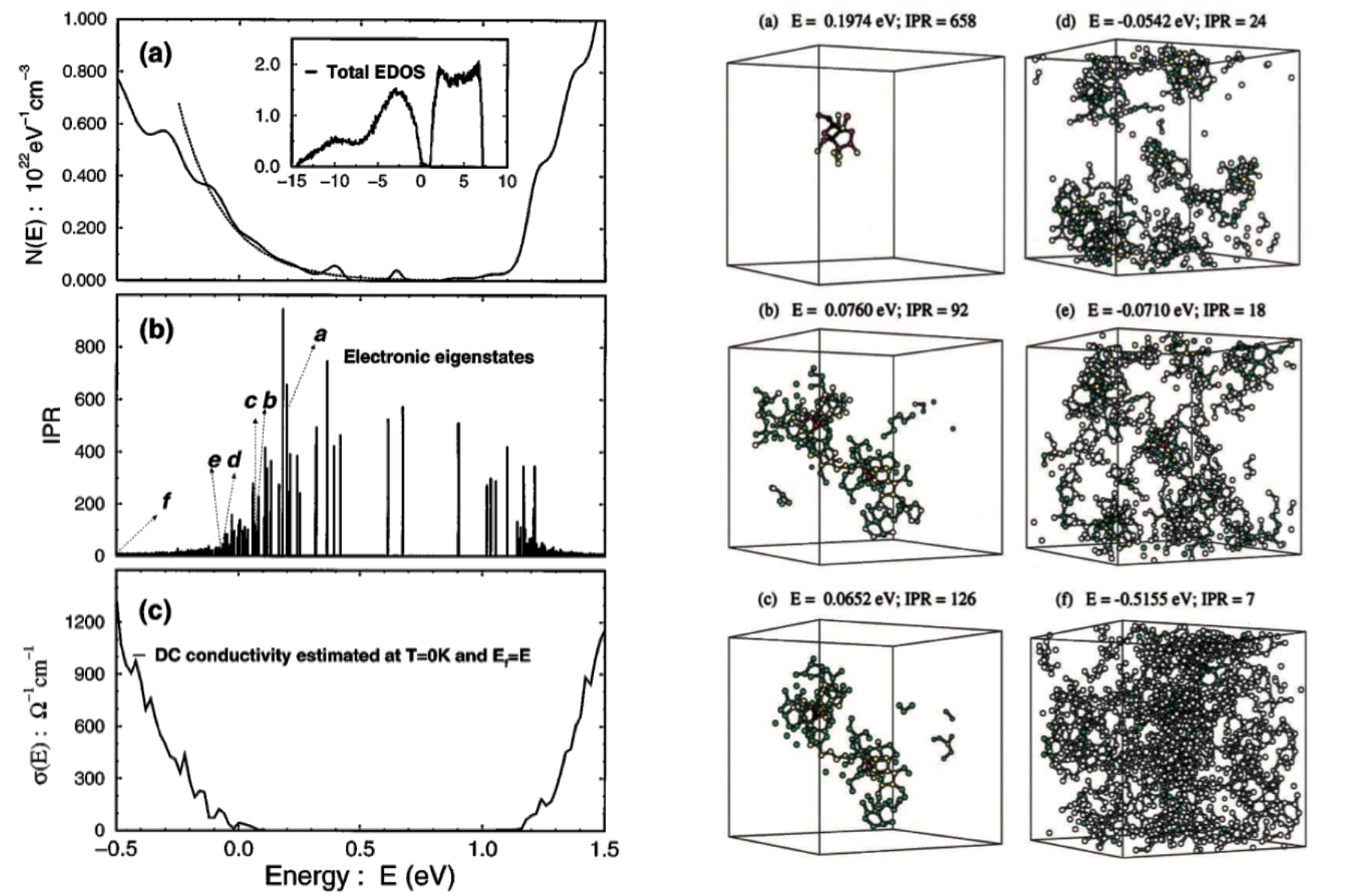}}
\caption{
Density of states, localization measures, conductivity, and
representative energy eigenstates for amorphous silicon. Charge densities associated with the states labeled in b) in the left panel are provided in a)-f) in the right panel. The figure illustrates
the  relationship between localization and transport and shows that
states near the mobility edges exhibit highly structured "blob and filament"
morphologies rather than simple point-like localization. Reprinted from J. Dong and D. A. Drabold, 1998, Atomistic Structure of Band-Tail States in Amorphous Silicon, Phys. Rev. Lett. 80:1928--1931\cite{dong1998atomistic}.
}
\label{fig:dong}
\end{figure}

Figure~\ref{fig:dong} summarizes several facets of this picture. The
electronic density of states identifies the distribution of available
electronic levels.  A simple estimate of the electrical conductivity roughly provides the energies of the valence and conduction mobility edges. Finally, real-space visualizations of individual eigenstates expose the atomic geometries associated with localization and the evolution of the structure of these states from highly localized in the middle of the gap to extended (into the conduction and valence bands).

A basic feature of these calculations is that localized states usually
possess highly anisotropic structure. Rather than appearing as compact
spherical objects centered on isolated defects, many tail states extend
along irregular pathways through the network. The resulting morphology of "blobs and filaments" in the language of Jim Phillips enable extended and highly anisotropic linkages, which determine the character of the mobility edges in a-Si\cite{fedders1998theoretical}\cite{Pan2008PRL}\cite{pan2008topological}.

Atomistic calculations reveal a more structured picture.
The fluctuations responsible for localization are not distributed
uniformly throughout space. Instead, they exhibit spatial correlations
that become visible only when realistic structural models are analyzed at
the atomic level.

The relationship between localization and conductivity provides a useful insight. Electrical transport is not determined solely by the existence and localization of electronic states: connectivity also matters\cite{dong1998atomistic}. Strongly localized states contribute nothing to macroscopic conduction, whereas states that overlap and form extended networks contribute substantially and determine the nature of the mobility edges. In this sense, conductivity emerges from connectivity and localization.


One of the unexpected discoveries to emerge from atomistic modeling was the existence of correlated bond-length subnetworks\cite{fedders1998theoretical,Pan2008PRL}. Detailed structural analyses revealed that (slightly) short bonds do not occur randomly throughout the structure. Instead, they preferentially occur in the vicinity of other short bonds. Likewise, slightly long bonds preferentially correlate with one another. Here ``slightly'' means a few hundredths of an \AA; these are mild departures from the mean with electronic consequences. These correlations produce filamentary structural motifs embedded within the amorphous network.

\begin{figure}[t]
\centering
\includegraphics[width=0.65\textwidth]{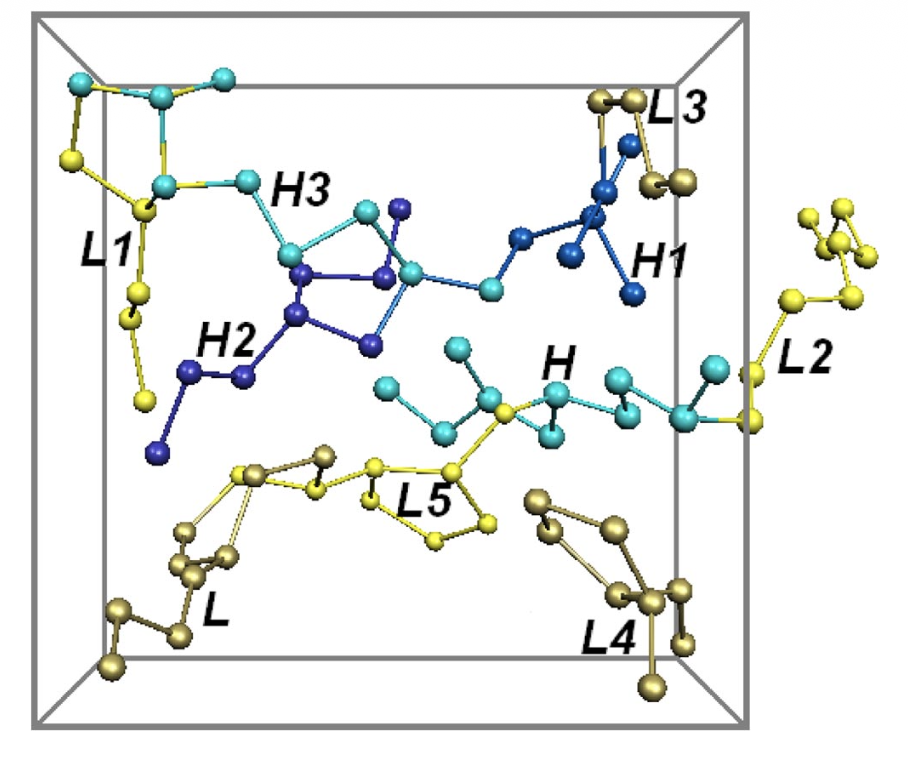}
\caption{%
Several of the highest occupied (H) and lowest unoccupied (L) molecular orbitals in WWW amorphous silicon\cite{Djordjevic1995}. These structures demonstrate that disorder is not random but instead exhibits significant self-organization. The HOMO states lie on a short-bond subnetwork, and the LUMO states on a long-bond subnetwork (adapted from Y. Pan, F. Inam, M. Zhang and D. A. Drabold, 2008, Atomistic Origin of Urbach Tails in Amorphous Silicon, Phys. Rev. Lett. 100:206403\cite{Pan2008PRL}; structure from Ref.~\cite{Djordjevic1995}).
}
\label{fig:pan}
\end{figure}

Figure~\ref{fig:pan} shows representative examples of these filamentary
structures. The short-bond and long-bond networks are visually distinct
and form interconnected pathways extending across substantial portions of
the model. Such structures would be difficult to infer from conventional
structural measures such as pair-correlation functions or diffraction
patterns. Their discovery depended entirely upon atomistic
real-space analysis.

The significance of these structural filaments extends beyond
topology. Subsequent studies\cite{pan2008topological}\cite{Pan2008PRL} established connections between these bond-length subnetworks, electronic localization and band tails. Valence-band-tail states exhibit strong correlations with short-bond filaments, whereas conduction-band-tail states preferentially occupy long-bond structures. Thus, the morphology of the electronic tail states reflects the geometry of the underlying structural correlations. This is a subtle and key form of "medium range order" in a-Si.

This connection provides one of the best examples of how local
structure determines electronic behavior in amorphous materials. The
electronic tails are physical manifestations of specific structural motifs within the network. Localization therefore serves as a bridge connecting atomic-scale geometry to macroscopic electronic properties.

The presence of such filaments enables an understanding of
Urbach tails\cite{Urbach1953}\cite{Pan2008PRL}\cite{inam2010hidden}. Traditionally, the exponential band tails observed in
optical measurements were understood as consequences of random
structural fluctuations. Atomistic simulations suggest that the fluctuations responsible for band-tail formation possess their own internal organization. The resulting electronic states inherit this organization and therefore exhibit characteristic filamentary morphologies.

\section{Tail States Are Dynamically Special}

The existence of localized tail states near the Fermi level has consequences that extend beyond their static electronic structure. A significant insight is that localized states are dynamically distinct from extended states\cite{drabold1999electronic}\cite{AttaFynn2004}\cite{prasai2016electrons} -- in that they respond differently to thermal motion, couple differently to lattice vibrations, and exhibit phonon-driven electronic fluctuations that are much larger than those found in the (extended state) interior of the electronic bands.

This implied that band-tail states were not merely passive participants in the electronic spectrum but also played a special and temperature-dependent role in the electrical phenomena observed in amorphous silicon. Instead of being viewed merely as localized electronic levels near the mobility edges, tail states emerged as the electronic states most strongly coupled to the lattice dynamics.

A simple physical argument\cite{AttaFynn2004, prasai2016electrons, drabold2000anderson} suggests why this should occur. An extended state is distributed over a large fraction of the system and therefore has support in many local environments. Small changes to any particular bond or angle contribute only weakly to the energy of the state. Localized states behave differently. Because their electronic charge distribution is concentrated within a relatively small structural region, changes to a limited number of bonds may significantly alter the electronic eigenvalue. Thermal motion therefore produces much larger electronic fluctuations.

Computer experiments reveal an approximate linear relationship between RMS fluctuation in eigenvalues near the gap and their localization (IPR). A simple explanation is given for this behavior\cite{drabold2000anderson}\cite{prasai2016electrons}\cite{AttaFynn2004}. Atomistic simulations confirmed this expectation in striking fashion. Localization and electron--phonon coupling thus emerge as intimately connected phenomena\cite{drabold1999electronic}\cite{drabold2000anderson}. 

\begin{figure}[!htbp]
\centering
\includegraphics[width=0.75\textwidth]{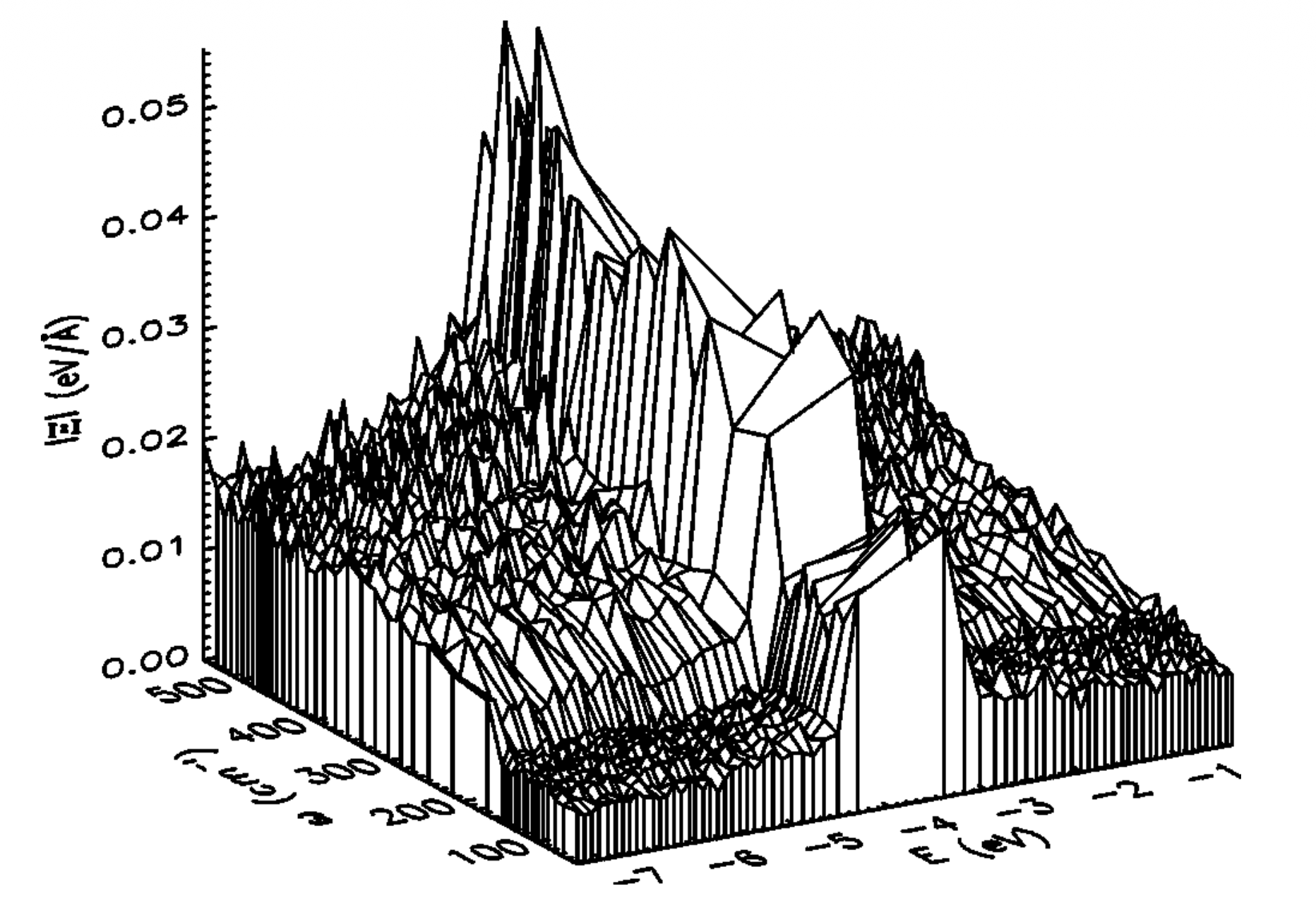}
\caption{
Electron (E)--phonon ($\omega$) coupling ($\Xi$) in amorphous WWW a-Si. The strongest coupling
occurs near the valence- and conduction-band edges where electronic
states are most strongly localized. The figure demonstrates the intimate
connection between localization and dynamical response. The optical gap is from ca. -5.0eV--4.0eV.
Reprinted from R. Atta-Fynn, P. Biswas and D. A. Drabold, 2004, Electron-Phonon Coupling Is Large for Localized States, Phys. Rev. B 69:245204\cite{AttaFynn2004}.
}
\label{fig:atta}
\end{figure}

Figure~\ref{fig:atta} illustrates this relationship. The
electron--phonon coupling strength increases dramatically as one
approaches the valence- and conduction-band tails. The strongest
interactions occur precisely within the energy range where localization
is most pronounced. This observation provides compelling evidence that
the tail states constitute a special subset of the electronic spectrum.

The resulting view differs significantly from a purely static view of
disorder. The electronic tail region should instead be viewed as a
dynamic environment in which the energies and characters of states
continuously fluctuate under the influence of lattice motion. Thermal
disorder and topological disorder become strongly intertwined.

Another consequence is spectral diffusion. Individual electronic levels
do not remain fixed as the network vibrates. The concept of "phonon-induced delocalization" of Thomas \cite{thomas2001transport} becomes important: tail and gap electron states are mixed by the electron-phonon coupling in the spirit of Landau-Zener tunneling\cite{landauzener}. This is quantified in calculations with the time-dependent Kohn-Sham equation\cite{tdse}. This thermally driven spectral diffusion provides a bridge between
structure, electrons and atomic dynamics. Localized states not only reflect structural organization; they also respond continuously to structural time evolution.

The consequences of enhanced electron--phonon coupling extend beyond
optical absorption. Carrier transport, defect formation, metastability,
and relaxation processes are all influenced by the exceptional
sensitivity of tail states to lattice motion.

The large electron-phonon coupling of tail states suggests that there could be special temperature dependence in observables depending on those states. It is probable that the utility of doped a-Si:H and related materials for microbolometer (IR imaging) applications exploits the "amplification" of thermal effects on electrons when the Fermi level is moved (by doping) into the (thermally sensitive) tail states. Thus, the temperature coefficient of resistivity is high for these materials, making them an excellent choice for "night vision" devices.

The strong coupling associated with localized states also reinforces one
of the broader themes of this paper. Disorder cannot be understood
simply in terms of static structure. The behavior of amorphous silicon
arises from an intimate interaction between topology, electronic
structure, and dynamics. Local organization within the network produces
localized states; localization enhances electron--phonon coupling; and
the resulting interaction feeds back into the electronic behavior of the
material.

\section{Function Follows Connectivity: Electronic Transport}

Historically, the problem of charge transport occupied a central position in the physics of amorphous semiconductors. In amorphous silicon, many
states near the Fermi level possess only limited spatial extent. The
problem is therefore not simply the existence of electronic states but
rather the manner in which those states connect or overlap each other.

This viewpoint is related to Mott's pictures of transport in disordered materials. The ability of carriers to move depends on the existence of energetically accessible pathways linking localized states. The microscopic details of those pathways, however, remained difficult to visualize.
Recent developments have changed this situation. Methods based on the Kubo-Greenwood\cite{Kubo1957}\cite{Greenwood1958} formalism now permit conductivity to be projected directly into real space. Rather than viewing transport as an abstract property of the spectrum, one can identify the actual regions of the network that carry current\cite{subedi2021space,ugwumadu2026realspacemappingelectronicconductivity}. These visualizations reveal transport pathways hidden within the amorphous structure and provide a connection between microscopic topology and macroscopic (electrical) functionality. Beside this "first principles" approach to transport, see also\cite{thomas2001transport, baranovski2006charge}

\begin{figure}[!htbp]
\centering
\includegraphics[width=\linewidth,height=0.70\textheight,keepaspectratio]{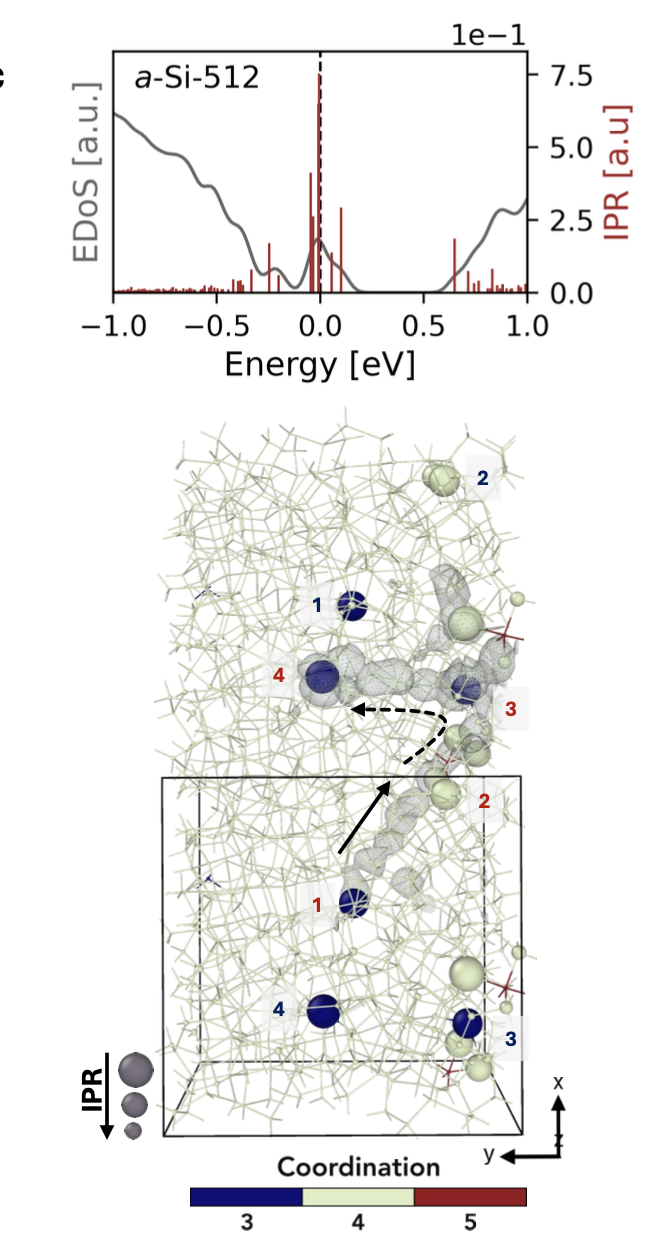}
\caption{%
Real-space conductivity pathway obtained using KuboMap\cite{ugwumadu2026realspacemappingelectronicconductivity} analysis. Top: density of states (gray) and IPR (red) for WWW a-Si\cite{Djordjevic1995}. Bottom: the corresponding KuboMap projection, shown as a gray isosurface on the atomic structure. Repetition of the supercell along [100] reveals a connected transport pathway, and selected atoms in the original and repeated cells are labeled 1--4: red labels indicate atoms along the conduction pathway, while blue labels mark corresponding atoms across the periodic image. The figure illustrates the role of connectivity in determining electrical conduction in amorphous silicon.
}
\label{fig:kubomap}
\end{figure}

Figure~\ref{fig:kubomap} illustrates a representative example using the
KuboMap\cite{ugwumadu2026realspacemappingelectronicconductivity} approach. The figure combines information about the electronic
density of states, localization measures, and conductivity with a
real-space visualization of the transport pathway itself. Instead of
being distributed uniformly throughout the network, the conductivity is
concentrated within a connected subnetwork associated primarily with
states near the Fermi level.

Transport does not arise from all atoms equally. The contributing regions are connected, and their morphology resembles the filaments of the previous section. One caution is in order. A map of where the current is carried is a projection, and a projection is not unique: the total conductivity is fixed, but its division among atoms is not. A different question is where a local change would alter the conductivity. We have recently shown that the derivative of the Kubo--Greenwood conductivity with respect to the Hamiltonian answers it exactly, free of the gauge ambiguity that afflicts eigenvector-based maps\cite{drabold2026sensitivity}. The answers differ. KuboMap follows the local density of states closely (median Spearman correlation 0.97); the sensitivity does not, and no allocation map predicts the response to removing an atom. Even so, the most sensitive bonds are not scattered. They form tree-like filaments of 24 to 38 atoms in the valence tail and looped networks deeper in the gap, far in excess of an LDOS-weighted random selection. These networks are largely lost in thermal snapshots at 300~K.

This visual similarity is unlikely to be accidental. Structural
filaments, localized electronic states, and transport pathways all
appear to reflect different manifestations of the same underlying
organizational principle. Local variations in topology create preferred
electronic environments. These environments generate localized states.
Overlap among such states establishes conducting pathways. Connectivity
therefore acts as the mechanism through which structural organization is
translated into material function.

The importance of connectivity becomes particularly apparent near
mobility edges. As the energy moves away from the deepest band tails,
localized states gradually begin to overlap. The resulting increase in
connectivity is reflected directly in the conductivity. The transition
from insulating to conducting behavior therefore corresponds not simply
to a change in localization length but to the emergence of a connected
electronic network\cite{dong1998atomistic}\cite{ludlam2005universal}.

This interpretation suggests a different way of thinking about the transport in disordered materials. Rather than asking whether a state is localized or
extended, it may be more informative to ask whether it is part of a
connected transport network.

\section{Function Follows Connectivity: Thermal Transport}

The idea that functionality follows connectivity emerged naturally from
the study of electronic transport. Conductivity was found to be
concentrated within connected subnetworks rather than distributed
uniformly throughout the amorphous structure. An important question
therefore arises: is this behavior unique to electronic transport, or
does it reflect a more general organizational principle operating
throughout the material?

Understanding heat transport in amorphous materials has long presented a
fundamental challenge. In crystalline solids, thermal conductivity is
often described in terms of propagating phonons characterized by well
defined wave vectors and mean free paths. Disorder destroys the
translational symmetry upon which this description rests. As a result,
many vibrational excitations in amorphous solids cannot be interpreted as
conventional phonons. The breakdown of the crystalline picture motivated
the development of alternative theoretical frameworks, most notably the
Allen--Feldman theory\cite{AllenFeldman1993,Feldman1993} of thermal transport in disordered systems.

The Allen--Feldman approach was an outstanding contribution providing the thermal conductivity essentially exactly, within the harmonic approximation. 
Heat transport arises through coupling among vibrational modes and can
persist even when traditional phonon-gas descriptions become
inappropriate. Subsequent atomistic simulations demonstrated that this
approach successfully described many aspects of thermal conductivity in
amorphous silicon and related materials.

Despite these advances, an important limitation remained. Traditional
thermal-conductivity calculations provide little information regarding
where heat actually flows within the structure. The calculation yields a
macroscopic conductivity but does not identify the atomic environments
responsible for carrying thermal energy. In much the same way that
electronic conductivity once appeared as a global property before the
development of KuboMap\cite{Ugwumadu2025SPTC} and electronic "space-projected conductivity"\cite{subedi2021space} analyses, thermal transport remained largely disconnected from its structural origins.

Recent developments in site-projected thermal conductivity (SPTC)\cite{Ugwumadu2025SPTC} have changed this situation. By assigning thermal-conductivity contributions to individual atomic environments, SPTC makes it possible to visualize heat transport directly in real space. The resulting maps provide a detailed picture of how thermal functionality is distributed
throughout an amorphous structure.

\begin{figure}[!htbp]
\centering
\includegraphics[width=\linewidth,height=0.75\textheight,keepaspectratio]{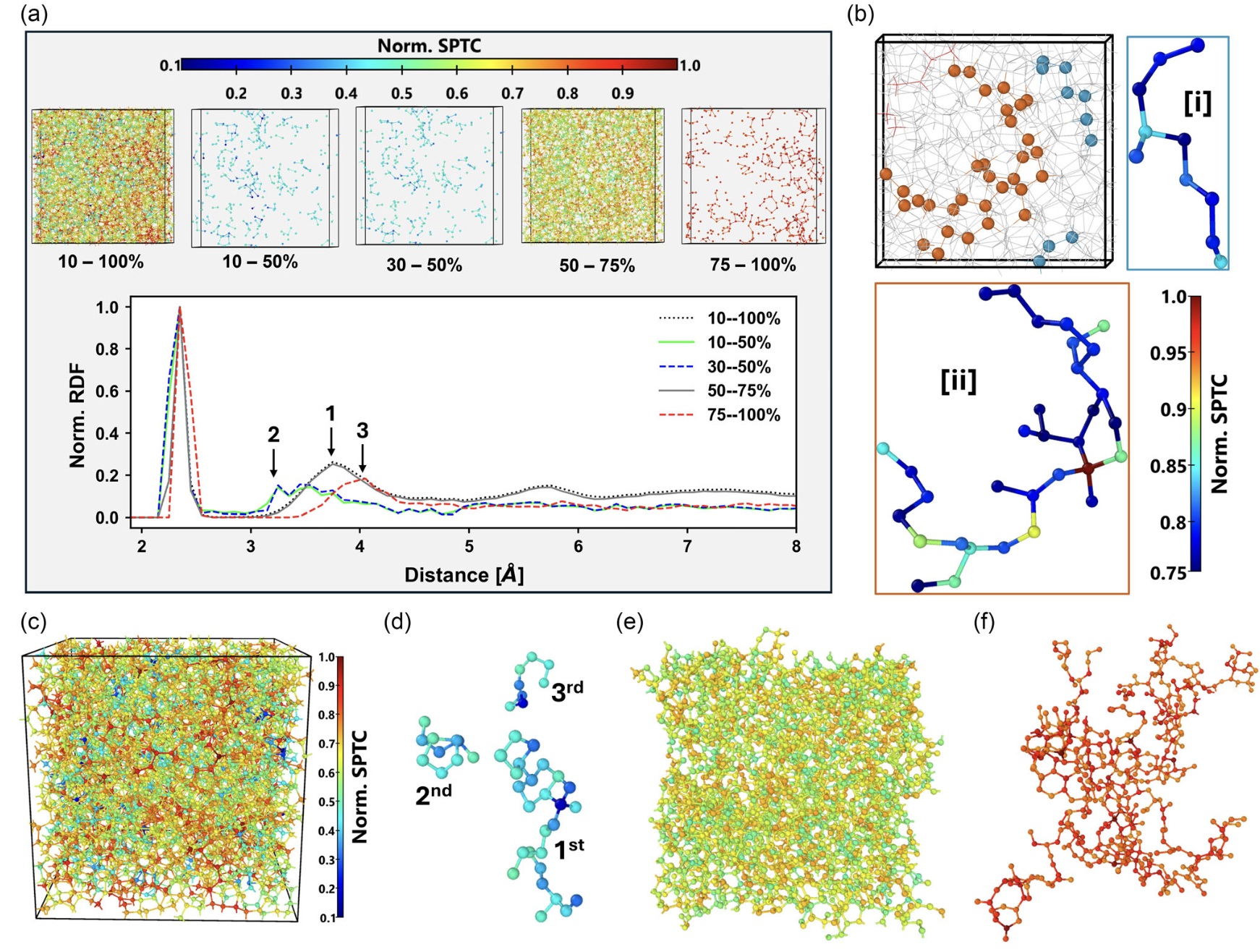}
\caption{%
SPTC analysis for two a-Si models containing 512 and 4096 atoms. (a) (Top) Spatial distribution of SPTC in the 4096-atom model segmented by range, with corresponding normalized radial distribution functions (RDFs). (b) High-SPTC filaments (SPTC $>$ 75\%) in the 512-atom model, with blue and brown filaments highlighted in panels (i) and (ii), respectively. (c) Full SPTC map across atomic sites in the 4096-atom model. Visualization of (d) the first, second, and third low-SPTC filaments (10\%--50\%); (e) the largest midrange SPTC cluster (10\%--50\%); and (f) the longest high-SPTC filament in the structure. Clusters in (d)--(f) are color-mapped by SPTC value (adapted from Ref.~\cite{Ugwumadu2025SPTC}, published under the CC BY 4.0 license; modified).
}
\label{fig:sptc}
\end{figure}

Figure~\ref{fig:sptc} presents a representative example. Thermal transport is
concentrated within specific regions of the structure. Atoms
making particularly strong contributions to conductivity form connected
subnetworks whose geometry is distinctly filamentary. These networks
stand in striking contrast to the traditional image of amorphous
materials as spatially homogeneous media.

Two features of the SPTC results deserve attention. The distribution of thermal activity is highly heterogeneous, with neighbors of similar coordination contributing very differently, and the active sites are spatially correlated into system-spanning pathways resembling the electronic ones. As with the conductivity maps, however, SPTC depends on how the potential energy is divided among atoms. In our recent harmonic calculations this dependence is moderate: 23\% of the spatial standard deviation of the map at single sites, and 9.5\% over regions of 4~\AA\ radius\cite{drabold2026thermal}. The gauge-free alternative is the exact response of $\kappa$ to the mass of each atom and the stiffness of each bond. It obeys an Euler sum rule and contains the heat-flow map as one of three exact terms. In amorphous and paracrystalline silicon the two maps are anti-correlated: where little heat flows, a heavier atom lowers $\kappa$, and where much heat flows it tends to raise it. The explanation is local softness. Soft regions carry little heat but act through the mixing of vibrational modes 1--2~meV apart. In paracrystalline silicon the grains conduct more heat per atom, but the disordered matrix controls the response, and the response map guides the placement of substituents\cite{drabold2026thermal}.

An important outcome is that structural filaments, electronic tail states, and both electrical and thermal transport pathways can exhibit similar, system-spanning geometries. While the microscopic mechanisms differ, the repeated appearance of filamentary subnetworks suggests that connectivity may be a useful organizing principle for amorphous silicon.

An implication is that transport-relevant functionality may be tunable by modifying the topology of these subnetworks (via processing, alloying, or structural modification), rather than only by changing averaged structural metrics.

\section{Conclusion}

Atomistic studies of amorphous silicon indicate that local tetrahedral chemistry largely survives disorder, while medium-range correlations (e.g., short/long-bond subnetworks) introduce spatial heterogeneity and filamentary motifs. Electronic tail states and both electronic and thermal transport can concentrate on connected subnetworks, suggesting that connectivity provides a useful lens for linking structure to function. Where current and heat are carried is a different problem from where a local change would alter them; the gauge-free sensitivities answer the second, and their strongest elements also cluster into connected subnetworks. Large-scale simulation and experiment should test this picture and its generality.

\bibliographystyle{elsarticle-num}
\bibliography{references}
\end{document}